%% file: main.tex
\documentclass{article}
\input{header}
\usepackage{fullpage, parskip}
\usepackage{array}
\usepackage[labelfont=it,textfont=it]{caption}
\usepackage{dsfont}
\usepackage{xurl}

\hypersetup{pdfborder = {0 0 0.5 [3 3]}, colorlinks = true, linkcolor = BrightRed, citecolor = SkyBlue}

\title{Accounting for Fatigue in NCAA Basketball \\ Using Minutes-Adjusted Plus-Minus}

\author{\textbf{Jared D. Fisher }\thanks{Contact corresponding author at fisher@stat.byu.edu.  We would like to thank Candace Berrett and Nathan Chantry for helpful discussions.
} \\  
{\normalsize Brigham Young University}  \and 
\textbf{Nathan Sandholtz}\\  
{\normalsize Brigham Young University} \and 
\textbf{Tyler S. Barlow}\\  
{\normalsize Brigham Young University} \\
}

\date{\today}

\begin{document}
 
\maketitle

\begin{abstract}
\input{section_abstract}   
\end{abstract}


\section{Introduction}
\label{sec:intro}
\input{section_introduction}

\section{Related Work}
\label{sec:lit}
\input{section_NEW_literature}

\section{Methodology}
\label{sec:meth}
\input{section_methodology}

\section{Posterior Parameter Estimates} 
\label{sec:results}
\input{section_results}

\section{Playing Time Optimization}
\label{sec:optimization}
\input{section_optimization}

\section{Conclusion}
\label{sec:discussion}
\input{section_discussion}

\bibliographystyle{plainnat}
\bibliography{References}
 
\newpage

\appendix

\section{Additional Results}
\label{app:table}

\input{appendix_table}

\section{Optimization Derivations}
\label{app:optimization}
\input{appendix_optimization}

\end{document}

%% file: header.tex
\usepackage{amsmath, amssymb, amsthm}
\usepackage{algpseudocode}
\usepackage{amsmath, amssymb, amsthm}
\usepackage{float, graphicx, multirow,subcaption, setspace}
\usepackage{comment}
\usepackage{url}
\usepackage{enumitem}
\usepackage{tikz}
\usepackage{bm, bbm}
\usetikzlibrary{shapes.geometric, positioning}
\usetikzlibrary{quotes, angles}
\usepackage{rotating}
\usepackage{hyperref}
\usepackage[round,authoryear]{natbib}
\usepackage[normalem]{ulem}

\definecolor{SkyBlue}{RGB}{14, 118, 188}
\definecolor{BrightRed}{RGB}{223, 82, 78}
\definecolor{Green638}{RGB}{165,255,118} 
\definecolor{FoamGreen}{RGB}{25, 200, 150}

\definecolor{RevisedRed}{RGB}{238, 51, 119}

\newlist{assumenum}{enumerate}{1}
\setlist[assumenum]{label=\textbf{A\theassumenumi}, ref=A\theassumenumi}

\newlist{assumenumx}{enumerate}{1}
\setlist[assumenumx]{label=\textbf{Ax\theassumenumxi}, ref=Ax\theassumenumxi}

\DeclareMathOperator*{\argmax}{arg\,max}

\theoremstyle{plain}

\theoremstyle{definition}

\newtheorem{ex}{Example}

\theoremstyle{plain}

%% file: section_abstract.tex
In basketball, in-game fatigue is widely believed to degrade player performance, yet standard player-evaluation models treat each player's contribution as fixed throughout a game. 
We address this gap by extending Regularized Adjusted Plus-Minus (RAPM) to a varying-coefficient framework in which each player's marginal contribution declines linearly with cumulative playing time. 
The model has a convenient collapsing property: it reduces to standard RAPM with one additional covariate, the shift-level difference in cumulative minutes between the home and away lineups. 
To regularize player effects, we use a hierarchical prior whose mean is linear in a player's average minutes per game, with team-specific intercepts. 
We fit the model in a Bayesian hierarchical framework using play-by-play data from NCAA Division I men's basketball games between Power Four conference teams from 2021--2025. 
We find a credible fatigue effect, with a player estimated to contribute 1.05 fewer points per 100 possessions after 30 minutes of play than when fully rested.
We also demonstrate a downstream playing-time optimization that translates the fitted model into actionable minute-allocation recommendations. 
The optimal allocations give the best players more minutes than coaches currently do, even after accounting for in-game fatigue.

%% file: section_introduction.tex
Fatigue is a universally accepted phenomenon in sports. Coaches, analysts, fans, and (sometimes) even players recognize that performance diminishes as exertion accumulates. In basketball, the concept of a player being a ``spark off the bench'', i.e. a fresh substitute who brings energy to a tired team, is predicated on the idea that performance degrades with playing time. 
Coaches manage minutes and stagger lineup rotations with this degradation implicitly in mind. Yet, despite the central role fatigue plays in substitution and playing-time decisions, the relationship between accumulated playing time and in-game player value has received little formal statistical attention.

A related idea that has received attention in basketball analytics is the relationship between a player’s offensive workload and efficiency, commonly referred to as the \textit{skill curve} or \textit{usage curve} \citep{oliver2004basketball,goldman2011allocative,goldman2017optimal}. Usage curves describe how shooting efficiency tends to decline as a player assumes a larger share of the offense, typically measured through shot attempts, free throws, and turnovers. Implicit in this framework is the notion that increased workload can degrade performance. However, usage curves are generally limited to offensive efficiency and do not account for a player’s overall contribution on the court. 

Adjusted plus-minus (APM) models provide a natural framework for studying this broader question. Rather than aggregating individual box-score statistics as many advanced metrics do, APM seeks to estimate a player’s total impact on team performance (as measured by score differential) while accounting for the teammates and opponents sharing the court. As a result, APM is a holistic metric that captures contributions beyond scoring, including defense, rebounding, playmaking, and other aspects of winning that are difficult to measure directly.
Traditional APM models assume that a player’s contribution remains constant throughout a game. However, if player effectiveness changes with accumulated playing time, this assumption confounds two distinct quantities: underlying player ability and fatigue-induced performance degradation. In other words, players who accumulate large workloads may appear less valuable not because they are less talented, but because they spend more time competing in a fatigued state. In this paper, we relax the constant-contribution assumption and propose a framework to account for fatigue in adjusted plus-minus models.

We propose a Bayesian varying-coefficient extension of adjusted plus-minus that allows player contributions to vary as a function of accumulated playing time. We call this method ``minutes-adjusted plus-minus'', or MAPM, and it differs from traditional APM models in two key ways. First, it uses a minutes-informed prior instead of traditional ridge regression on the player-specific coefficient parameters, which allows the regularization of the parameters to reflect a player's average playing time instead of simply regularizing toward zero. Second, MAPM has an explicit component to capture within-game changes in player effectiveness as a function of cumulative playing-time.

Applying the model to NCAA Division I men’s basketball, we find that a player's on-court value decreases by 0.035 points per 100 possessions for every minute played.  
Practically, this means that on a typical roster, the best player performs about as well after 30 minutes as the fourth-best player does when fresh, and the fourth-best player after 30 minutes performs about as well as a fresh sixth-best player.
We also demonstrate how the resulting MAPM estimates can be used not only for player evaluation but also to study minute-allocation decisions.  Maximizing a team's expected point differential, the resulting optimal allocations concentrate minutes among fewer players than coaches typically use. 

More broadly, the framework we introduce illustrates how commonly available game play-by-play or substitution-level data can be used to better estimate player value as well as learn about player fatigue. This expands the types of performance questions that can be studied in leagues, sports, and historical datasets where modern technology like tracking data is not readily available.  
   
The remainder of the paper is organized as follows. Section~\ref{sec:lit} reviews related work on adjusted plus-minus models, fatigue, and time-varying player-performance modeling. Section~\ref{sec:meth} describes the NCAA play-by-play data and develops the varying-coefficient APM model and its minutes-informed prior specification. Section~\ref{sec:results} presents posterior estimates of the fatigue effect and player abilities. Section~\ref{sec:optimization} formulates and solves the playing-time optimization and compares the results with observed coaching decisions. Section~\ref{sec:discussion} concludes with implications and directions for future work. 

%% file: section_NEW_literature.tex
\subsection{Adjusted plus-minus models}

Adjusted plus-minus (APM) models estimate player value from observational lineup data by relating scoring outcomes to the players on the court. Originally developed in basketball \citep{rosenbaum2004measuring, ilardi2007apm}, APM seeks to separate an individual player’s contribution from those of their teammates and opponents. However, the resulting regression has two estimation problems. First, the covariates are highly collinear because players frequently appear on the court together. Second, some players are rarely observed and provide little data for estimating their effects.  

The primary way these issues are addressed is by applying  ridge regression to stabilize player estimates. Introduced by \cite{sill2010improved} and called Regularized Adjusted Plus-Minus (RAPM), this approach has become the dominant implementation of APM. Subsequent work has extended RAPM through Bayesian formulations, offensive-defensive decompositions, alternative outcome measures, and dynamic player effects \citep{fearnhead2011estimating, deshpande2016estimating, engelmann2017possession}.  
Similar approaches have since been applied across numerous team sports. We refer the interested reader to \cite{hvattum2019comprehensive}  and \cite{macdonald2025using} for reviews. 

It is also worth noting that the aforementioned second problem (insufficient sample size) is also commonly addressed in RAPM models by dropping players from the model if their playing time is below a certain threshold. Essentially, this is the strongest version of regularization as it fixes those players' RAPM values at 0. In recent work, however, \cite{watts2026dummy} find that including dummy variables for the number of dropped players in the lineup allows for superior out-of-sample performance. In essence, instead of forcing those players' coefficients to be zero, they may be jointly estimated as some other value.

Despite substantial methodological development, existing APM models almost universally assume that player contributions remain constant within a season and certainly a game. Extensions have allowed player effects to evolve across seasons \citep{fearnhead2011estimating}, but comparatively little attention has been paid to within-game variation arising from accumulated playing time and fatigue.

\subsection{Fatigue and performance degradation in basketball}

The sports science literature has long recognized fatigue as a multidimensional phenomenon affecting athletic performance. Reviews by \cite{edwards2018monitoring} and \cite{stojanovic2018activity} document declines in a variety of physical measures over the course of basketball games, including running intensity, sprint frequency, jump performance, and other physiological markers. Fatigue has also been linked to increases in turnovers, poorer decision-making, reductions in shooting accuracy, and changes in collective team behavior \citep{moreira2018mental, cao2022mental, li2025changes, cao2024effects}. These references represent only a small sample of a much larger literature.  
While this body of work provides substantial evidence that performance changes as exertion accumulates, much of it is based on controlled experiments, physiological measurements, or isolated performance outcomes rather than observed competitive game performance. Moreover, these studies generally focus on specific dimensions of performance rather than overall player value.

Basketball analytics has approached fatigue from a different perspective. Rather than measuring physiological markers directly, most studies examine how workload influences specific basketball outcomes. 
The usage curve literature, for example, models the decline in shooting efficiency as a player’s offensive workload increases \citep{oliver2004basketball, goldman2011allocative}. 
Other work has used player-tracking data to quantify fatigue through distance traveled and movement patterns \citep{stephen2021tired}, while studies of schedule congestion and back-to-back games have documented performance declines associated with inadequate rest \citep{entine2008role, esteves2021basketball}. Collectively, this literature provides substantial evidence that fatigue affects basketball performance, but it typically focuses on particular dimensions of the game rather than how a player's overall contribution varies during a game.

\subsection{Optimizing player rotations and playing time}

A natural consequence of fatigue is the need to make player substitutions and share playing time across multiple players on a team. 
Research on player rotations has examined how teams distribute playing time and how that allocation might be optimized. 
\cite{hughes2017approximate} used a dynamic programming approach that accounted for changes in players' endurance levels to find an optimal rotation strategy. Their substitution policy resulted in higher cumulative lineup value across simulated games than a fixed rotation or even a ``greedy'' lineup where the next-best player is subbed in.
\cite{cardazzi2024sports} found that distributions of playing time closer to even were associated with a higher winning percentage across teams in the NBA, after accounting for team talent.
\cite{sampaio2026rotation} looked at player rotation patterns for teams across two seasons of EuroLeague basketball and found team-specific patterns that persisted between seasons.

\cite{chan2024case} combine APM estimates with a model of fatigue to allocate minutes in a different sport, wheelchair rugby. Though not basketball, wheelchair rugby's substitution rules are similar to how basketball teams think about player skills and positions.  They fit a standard APM model to a dataset of shifts and then solve several playing-time problems using linear and mixed-integer optimization models for lineup selection. 
Their fatigue rate is posited to be a step function, and though it is not estimated from data, having a function allows them to consider optimal allocation of minutes in the synthetic example.   

%% file: section_methodology.tex
\subsection{Shift-level data}

The observational unit in our analysis is a \emph{shift}: a contiguous period of game time during which the ten players on the court remain unchanged.  
Shifts begin and end whenever a substitution occurs or a period boundary is reached. For each shift, play-by-play data provide the players on the court, the points scored by each team, the number of possessions, and the duration of the shift. This definition of shift does have some nuances to consider, the most notable of which is free throws. We attribute any points scored on free throws to the shift in which the foul was called, whose ten players are not necessarily those who were on the court when the free throws were made. 

The data we use for this analysis consist of all players, scores, and playing time for all shifts from NCAA Division I men's basketball games between teams from the ``Power Four" conferences over four seasons, from the 2021--22 season through 2024--25.\footnote{The Power Four conferences include the ACC, Big Ten, Big 12, and SEC. Fifteen of the 68 teams in our data joined one of these conferences during this interval and thus have fewer games than the rest of the teams. BYU, Cincinnati, Houston, and UCF joined in 2023--24, and Arizona, Arizona State, California, Colorado, Oregon, SMU, Stanford, UCLA, USC, Utah, and Washington joined in 2024--25.} 
Table \ref{tab:data} shows the first five and last five shifts from the 2025 NCAA championship game, Florida vs. Houston. 
The Home/Away lineup columns report the player names of the five players on the court for their respective teams. 
For each shift, we also know how many possessions occurred,  how much the score changed during the shift (home team points scored minus away team points scored), and how many minutes of game time the shift lasted. 
 These data were scraped using the bigBallR package \citep{bigballR}.\footnote{Although the NCAA's pbp data list the ten players on the court for every play, these fields can lag a few events behind each substitution, so points and possessions are sometimes attributed to the incorrect shift.  We did not try to correct these instances in our analysis, as doing so requires guesswork and subjectivity.}

\begin{table}[H]
\centering
\scriptsize
\begin{tabular}{cllrrc}
 & Home Lineup (Houston) & Away Lineup (Florida) & \multicolumn{1}{c}{Poss.}  & \shortstack{Score\\diff.}   & Minutes \\\hline
1 & Sharp, Tugler, Roberts, Cryer, Uzan
  & Condon, Martin, Chinyelu, Clayton, Richard
  & 13 & 0 & 4.07 \\
2 & Sharp, Francis, Roberts, Cryer, Uzan
  & Martin, Handlogten, Haugh, Clayton, Richard
  & 5 & 0 & 0.85 \\
3 & Sharp, Francis, Roberts, Cryer, Uzan
  & Martin, Aberdeen, Handlogten, Haugh, Clayton
  & 5 & 0 & 1.37 \\
4 & Francis, Tugler, Cryer, Uzan, Arceneaux
  & Martin, Aberdeen, Handlogten, Haugh, Clayton
  & 2 & 0 & 0.52 \\
5 & Francis, Tugler, Cryer, Uzan, Arceneaux
  & Condon, Aberdeen, Haugh, Clayton, Richard
  & 3 & 2 & 1.12 \\
$\vdots$ & \multicolumn{1}{c}{$\vdots$} & \multicolumn{1}{c}{$\vdots$} & \multicolumn{1}{r}{$\vdots$} & $\vdots$ & \multicolumn{1}{c}{$\vdots$} \\
27 & Sharp, Francis, Roberts, Cryer, Uzan
  & Condon, Martin, Haugh, Clayton, Richard
  & 3 & $-3$ & 1.10 \\
28 & Sharp, Tugler, Roberts, Cryer, Uzan
  & Condon, Martin, Haugh, Clayton, Richard
  & 6 & $-1$ & 1.53 \\
29 & Sharp, Francis, Roberts, Cryer, Uzan
  & Condon, Martin, Haugh, Clayton, Richard
  & 1 & 0 & 0.33 \\
30 & Sharp, Francis, Roberts, Uzan, Wilson
  & Martin, Aberdeen, Haugh, Clayton, Richard
  & 1 & $-1$ & 0.12 \\
31 & Sharp, Francis, Roberts, Cryer, Uzan
  & Condon, Martin, Haugh, Clayton, Richard
  & 1 & 0 & 0.32 \\
\hline
\end{tabular}
\caption{Example of shift-level data from the 2025 NCAA championship game between Houston and Florida, showing the first five and last five of the game's 31 shifts.}
\label{tab:data}
\end{table}
 
\subsection{Baseline adjusted plus-minus model}

We begin by specifying the traditional adjusted plus-minus (APM) model.
Let $i=1,\ldots,I$ index shifts and $j=1,\ldots,J$ index players.
Let $y_i$ denote the outcome for shift $i$, defined as the points scored by the home team minus the points scored by the away team during the shift, standardized to a per-100-possession basis. 
The baseline APM model is
\begin{align}
y_i = \eta \mathds{1}_i + \sum_{j=1}^{J} \beta_j x_{ij} + \epsilon_i,
\label{eq:apm}
\end{align}
where $\eta$ is the home advantage (at the shift level),  $\mathds{1}_i$ is an indicator that shift $i$'s game was played at the home team's arena (i.e., not at a neutral site), and $\epsilon_i$ is an additive error term. The covariate $x_{ij}$ indicates whether player $j$ participated in shift $i$, taking value $1$ if player $j$ was on the court for the home team, $-1$ if player $j$ was on the court for the away team, and $0$ otherwise. The player-specific coefficients $\beta_j$, $j=1,\ldots,J$, are the primary quantities of interest and represent each player’s estimated contribution to the shift-level scoring margin $y_i$, adjusted for the other players on the court.

The APM model can be viewed as a regression of shift-level outcomes $y$ on a structured lineup design matrix $X$. However, estimation in this model is challenging because the columns of $X$ are often highly collinear since players tend to appear repeatedly with the same teammates. In addition, players with limited playing time are only weakly identified, leading to high-variance and potentially unstable estimates. For example, a player who appears only briefly in a single game may receive an extreme estimate based on very little information.

Two common approaches are used to mitigate these issues. The first is to remove players below a low-minute playing-time threshold from the design matrix, effectively fixing their $\beta_j$ values at zero.  These excluded players then serve as the reference group, often referred to as ``replacement level", since such low-minute players can generally be signed to a roster quickly and at little cost. The second is to regularize the APM estimates, most commonly through ridge regression \citep{sill2010improved}. We instead address both lineup collinearity and sparse player exposure through a Bayesian formulation, in which prior distributions provide explicit regularization for player effects and no players are dropped from the dataset.

\subsection{Fatigue-augmented player effects through varying-coefficient regression} \label{sec:fatigue_structure}

We propose modifying the traditional APM model in \eqref{eq:apm} using a varying-coefficient regression framework \citep{hastie1993varying}. Specifically, we allow each player’s contribution to depend on their accumulated playing time within the game:
\begin{equation}
y_i = \eta \mathds{1}_i + \sum_{j=1}^J \beta_j(t_{ij})x_{ij} + \epsilon_i,
\label{eq:fapm}
\end{equation}
where $t_{ij}$ is the total amount of time player $j$ has played in the game up to shift $i$, measured immediately before shift $i$ begins. Thus, at the beginning of a game, $t_{ij}=0$ for all players $j$. As the game progresses, players accumulate playing time, which we use as a proxy for fatigue.

We model the effect of accumulated playing time using the linear specification
\begin{equation}
\beta_j(t_{ij}) = \alpha_j + \phi t_{ij},
\label{eq:beta}
\end{equation}
where $\alpha_j$ is player $j$’s baseline skill level when fully rested and $\phi$ is a global linear fatigue rate.\footnote{We also explored a global quadratic fatigue function, but found no evidence of an effect beyond the linear term.} Under this parameterization, negative values of $\phi$ correspond to declining player effectiveness as accumulated playing time increases. Although it is plausible that players fatigue at different rates, we adopt a common fatigue rate across players as APM models are already estimated in a low signal-to-noise setting.

\begin{figure}[H]
    \centering
    \begin{subfigure}[b]{0.49\linewidth}
        \centering
        \includegraphics[width=\linewidth]{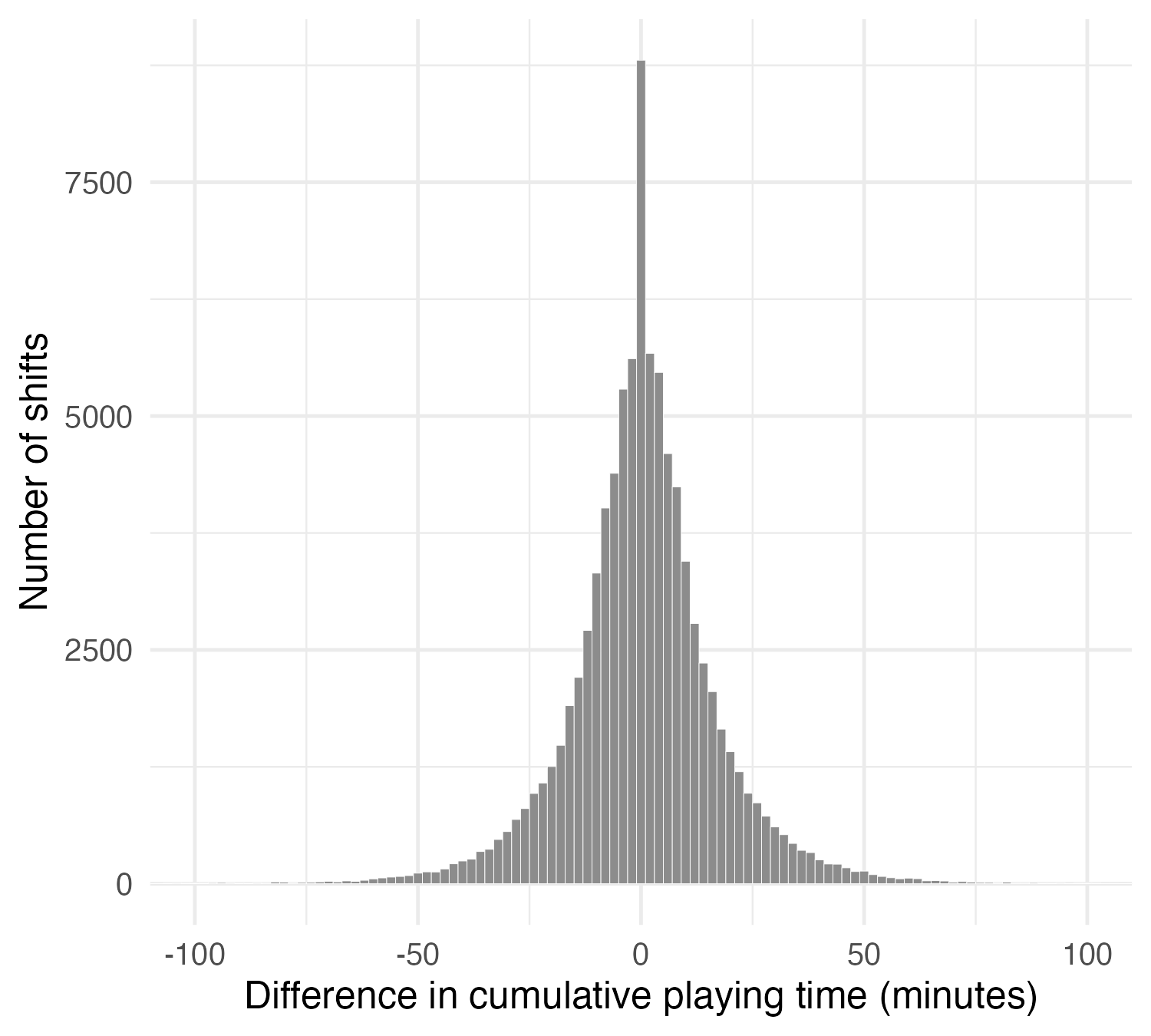}
        \caption{}
        \label{fig:tpdiff_hist}
    \end{subfigure}
    \hfill
    \begin{subfigure}[b]{0.49\linewidth}
        \centering
        \includegraphics[width=\linewidth]{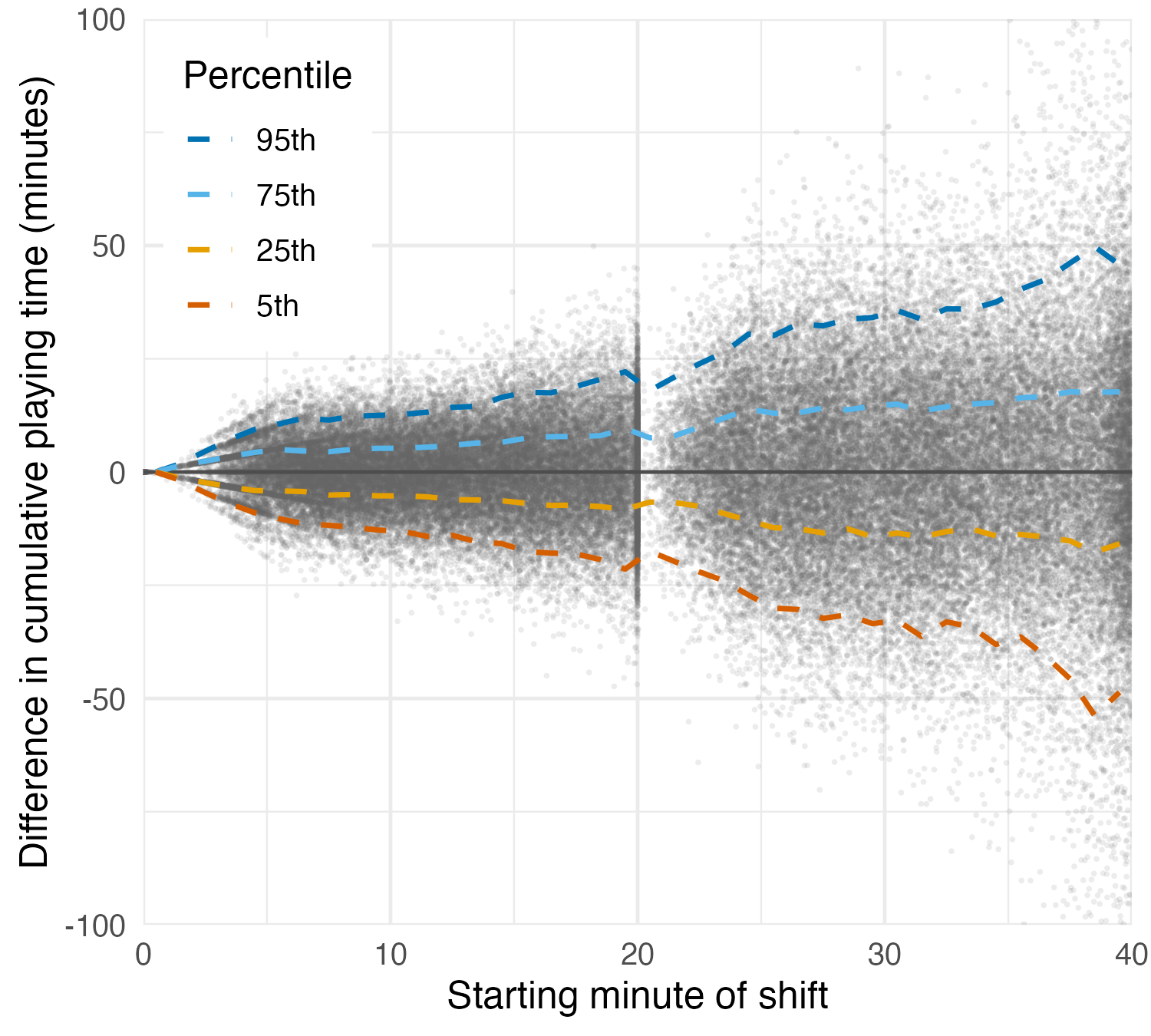}
        \caption{}
        \label{fig:tpdiff_minute}
    \end{subfigure}
    \caption{The fatigue covariate $\sum_{j} t_{ij}x_{ij}$, the difference between the home and away lineups' cumulative playing time before each shift. (a) Histogram across all shifts. (b) The same covariate against the minute of the game at which each shift starts, with dashed lines showing the 5th, 25th, 75th, and 95th percentiles within each minute. Both panels are truncated at $\pm 100$ minutes, which excludes 0.1\% of shifts, and (b) omits overtime.}
    \label{fig:tpdiff}
\end{figure}

This formulation has the useful consequence of reducing to a standard regression model. Combining Equations \eqref{eq:fapm} and \eqref{eq:beta},
\begin{align}
y_i
&= \eta \mathds{1}_i + \sum_{j=1}^{J} [\alpha_j + \phi t_{ij}] x_{ij} + \epsilon_i \\
&= \eta \mathds{1}_i + \sum_{j=1}^{J} \alpha_j x_{ij}
+ \phi \left(\sum_{j=1}^{J} t_{ij}x_{ij}\right)
+ \epsilon_i,
\end{align}
where the term $\sum_{j=1}^{J} t_{ij}x_{ij}$ is the difference between the cumulative playing time of the home lineup and the cumulative playing time of the away lineup, measured before shift $i$ begins. For example, if the five players currently on the court for the home team have, in aggregate, played five more minutes than the five players currently on the court for the away team, then this summation equals $5.0$. 
Figure~\ref{fig:tpdiff} summarizes this covariate across the 89,707 shifts in our data. It is centered at zero (Figure~\ref{fig:tpdiff_hist}), since neither home nor away lineups are systematically more fatigued, and its spread grows steadily over the course of a game (Figure~\ref{fig:tpdiff_minute}). Early in the first half the two lineups differ by only a few minutes, while by the end of regulation the middle 90\% of shifts span roughly $\pm 50$ minutes. As a result, second-half shifts account for about 88\% of the covariate's total sum of squares, and therefore most of the information about $\phi$.

\subsection{Minutes-informed prior for player effects} \label{sec:minutes_informed_prior}

The literature on adjusted plus-minus (APM) modeling suggests that player ability parameters, $\alpha_j$, require regularization for two reasons: (1) each player's shift-level indicator $x_{ij}$ is highly collinear with those of their teammates, and (2) many players receive little playing time and therefore have limited lineup-level data. Both factors increase the variance of coefficient estimates.  RAPM addresses these challenges by using ridge regression to shrink player effects toward zero, which reduces the variance of the estimates at the cost of introducing some bias, typically lowering their overall error.  However, regularizing toward zero implies that players with little observed playing time are of average skill level in expectation.  We argue that this implicit assumption built into RAPM does not reflect the typical belief that playing time is correlated with player ability. 
We propose that, \emph{a priori}, players that receive few minutes of playing time should instead be considered below average.  

Accordingly, rather than centering all player effects at zero, we allow the prior mean for $\alpha_j$ to depend on player usage and team context:
\begin{align*}
\alpha_j \sim N\big(\theta_{T_j} + \omega (\mathrm{mpg}_j - \overline{\mathrm{mpg}}), \sigma_\alpha^2\big),
\end{align*}
where $\mathrm{mpg}_j$ is player $j$’s average minutes per game, $\overline{\mathrm{mpg}}$ is the average of $\mathrm{mpg}_j$ across all players, and $T_j$ indexes the team for player $j$. This specification uses playing time as a noisy proxy for latent ability.  
Players who receive more minutes presumably have higher ability on average (i.e., $\omega$ is expected to be positive), but the relationship is learned from the data. The team-specific intercept $\theta_{T_j}$ allows the ability implied by a given number of minutes to vary by team, since a player who earns heavy minutes on a strong team is likely better than one who earns the same minutes on a weaker team. The team parameters also receive a normal prior, $\theta_{T_j} \sim N(0, \sigma^2_\theta)$, centered at zero so that zero represents an average Power Four conference team.

Because players may change teams or roles across seasons, we treat each player-season combination as a distinct player index $j$. 
This allows the model to capture changes in player ability over time. While each player-season $j$ and each team $T$ have their own fixed effects, the model still shares information across seasons/teams/players through the global parameters $\omega$, $\sigma_\alpha$, and $\sigma_\theta$.

\subsection{Full Bayesian model specification}

We now integrate the ideas described in Sections \ref{sec:fatigue_structure} and \ref{sec:minutes_informed_prior} within a full Bayesian model specification, which we refer to as minutes-adjusted plus-minus (MAPM):
\begin{align}
y_i &\sim N\Big(\eta \mathds{1}_i + \sum_{j=1}^{J} \alpha_j x_{ij} + \phi \sum_{j=1}^{J} t_{ij}x_{ij}, \; \sigma_y^2/p_i\Big), \label{eq:likelihood} \\
\alpha_j &\sim N\big(\theta_{T_j} + \omega (\mathrm{mpg}_j - \overline{\mathrm{mpg}}), \; \sigma_\alpha^2\big), \label{eq:minutes_prior} \\
\theta_{T_j} &\sim N(0, \sigma^2_\theta), \label{eq:theta}
\end{align}
where $p_i$ is the number of possessions in shift $i$ and all other terms are as defined above. The variance $\sigma_y^2/p_i$ gives greater weight to shifts with more possessions, which contain more information about player performance, and is analogous to weighted least squares for a per-possession outcome.

We use flat priors for the global parameters $\eta$, $\omega$, and $\phi$, and we constrain $\eta$ and $\omega$ to be positive.\footnote{Flat priors were chosen for simplicity after we found that more specific priors produced effectively the same results.} 
Home-court advantage $\eta$ is widely considered to be positive, indicating that the home team performs better on average, as the moniker suggests. We require $\omega$ to be positive to reflect that, on average, within a specific team, players receiving more minutes are the team's better players. We hypothesize that $\phi$ is negative, meaning that, on average, player performance decreases with time played. However, we leave $\phi$ unconstrained so that the posterior probability of $\phi < 0$ can quantify the evidence for the fatigue effect. 
Finally, the standard deviations $\sigma_y$, $\sigma_\alpha$, and $\sigma_\theta$ also receive flat priors, restricted to positive values.

%% file: section_results.tex
We fit the model specified in \eqref{eq:likelihood}--\eqref{eq:theta} in Stan with four chains \citep{carpenter2017stan,guo2020package}. Each chain ran for 20,000 iterations with the first 5,000 discarded as warmup, resulting in 60,000 posterior samples across all chains. All parameters had $\hat{R} \approx 1$ and effective sample sizes greater than 400, as recommended by \cite{vehtari2021rank}. 
Table \ref{tab:posterior_estimates} summarizes the posterior distributions of our model's three global coefficients. The posterior distributions of the three global standard deviation parameters are summarized in Appendix \ref{app:table}.

\begin{table}[t]
\centering
\small
\begin{tabular}{clrrr}
Parameter & Interpretation & Posterior Mean & 2.5th Percentile & 97.5th Percentile \\
\hline
$\phi$ 
  & Fatigue effect per cumulative player-minute 
  & $-0.035$ 
  & $-0.070$
  & 0.000 \\

$\eta$ 
  & Home-court advantage 
  & 2.638
  & 2.196
  & 3.080 \\

$\omega$ 
  & MPG slope in player-effect prior mean 
  & 0.168
  & 0.142
  & 0.195 \\
   
\hline
\end{tabular}
\caption{Posterior summaries of the model's three global coefficients.
}
\label{tab:posterior_estimates}
\end{table}
 
 The posterior mean fatigue effect is $\hat\phi = -0.035$ with a 95\% credible interval of ($-0.07$, $0.00$). This implies that a player who has accumulated 30 minutes of playing time is expected to contribute 1.05 fewer points per 100 possessions than when fully rested.  The posterior probability of $\phi < 0$ is 0.974, which provides strong evidence that player effectiveness decreases as cumulative playing time increases.  

 The estimated home-court advantage is $\hat{\eta}=2.6$ points per 100 possessions, with a 95\% credible interval of (2.2, 3.1), indicating a modest advantage for home teams after controlling for player ability and fatigue. The median number of possessions per game in our dataset is about 137, which would imply a home-court advantage of about 3.56 points per game.    This is consistent with other studies on the home-court point advantage in the NCAA \citep{harville1994home, pomeroy_hca2} and with betting lines, which usually place the home court advantage between 2 and 4 points in college games \citep{pomeroy_hca1}.

Finally, the posterior estimate of $\hat{\omega} = 0.17$  indicates that players who receive more minutes per game tend to have higher baseline ability estimates, supporting the use of average playing time as an informative predictor in the hierarchical prior specification. Specifically, all else equal, a player who averages 10 more minutes per game is expected, a priori, to have a baseline contribution approximately 1.7 points per 100 possessions higher.

\subsection{Estimated player and team fixed effects}
\label{sec:fixedeffects}

\begin{figure}
    \centering
    \includegraphics[trim = 0.4in 0in 0in 0in, clip, width=.9\linewidth]{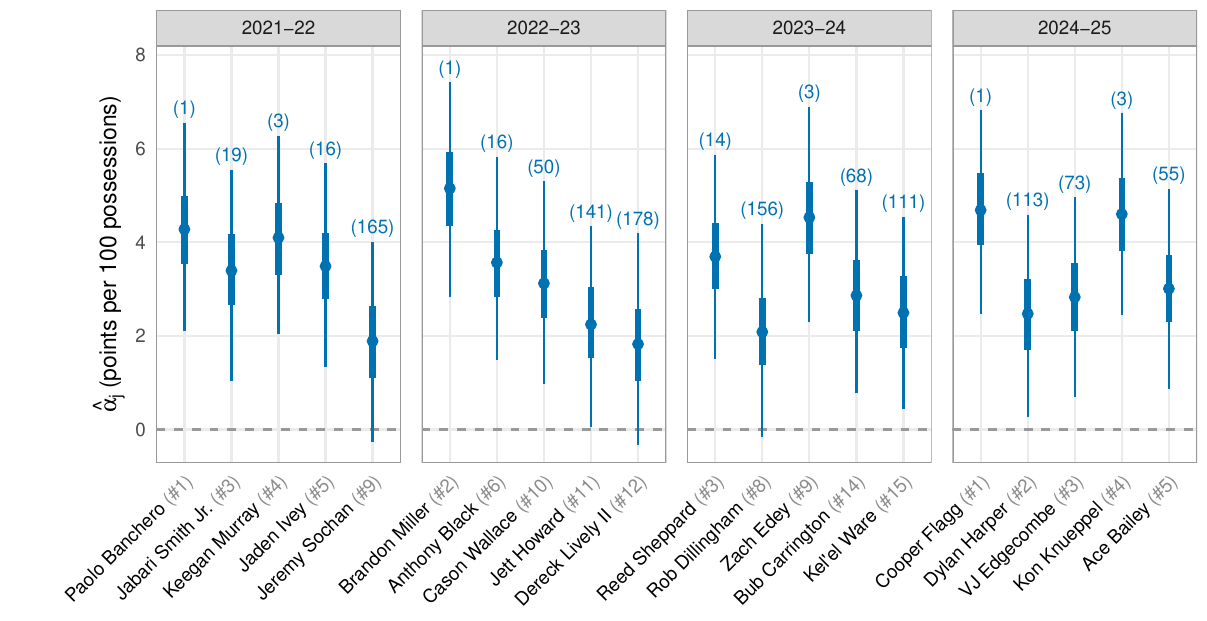}
    \caption{Posterior summaries of the MAPM parameters $\alpha_j$ for the first five players from Power Four programs selected in each NBA draft, shown for the college season preceding that draft. Points are posterior means, and thick and thin segments are 50\% and 95\% credible intervals. Blue numbers in parentheses give each player's rank by posterior mean among all Power Four players that season, and gray numbers give each player's overall draft pick.}
    \label{fig:alphas}
\end{figure}

Figure \ref{fig:alphas} shows, for each season, the posterior distributions of $\alpha_j$ for the first five players from Power Four programs that were selected in the subsequent NBA draft. If the model were perfect and if the NBA only drafted a player based on their current talent level, then we'd expect the ordering of posterior means (the numbers above the box plots) to be one through five.\footnote{Both the players shown and their corresponding ranks are limited to Power Four programs, so international players (e.g., Victor Wembanyama, the first pick in 2023) affect neither. This is why a player's overall draft pick (gray) can be larger than their position among the five players shown.} 
Of course, though, professional teams draft players based on forecasts of future ability. Yet, as anecdotal support of our model, in three of these four seasons the player with the highest posterior mean $\hat\alpha_j$ was also the highest drafted college player in that subsequent NBA draft (Banchero, Miller, and Flagg).

\begin{figure}
    \centering
    \includegraphics[width=0.95\linewidth]{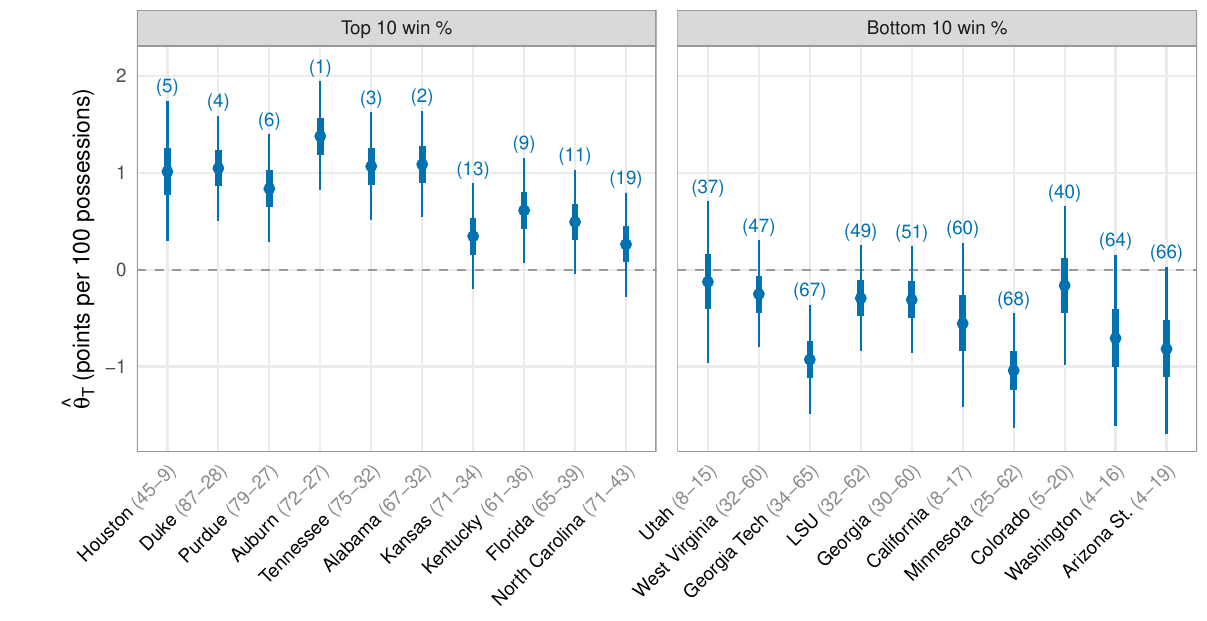}
    \caption{Posterior team effects $\theta_T$ for the ten teams with the highest and the ten teams with the lowest winning percentages in the games between Power Four teams in our data, ordered by winning percentage. Gray numbers in parentheses give each team's win-loss record in those games. 
    Points are posterior means, and thick and thin segments are 50\% and 95\% credible intervals. Blue numbers in parentheses give each team's rank by posterior mean among all 68 teams in the dataset.}
    \label{fig:theta_winpct}
\end{figure}

To put the size of the fatigue effect in context, we compare it to the typical spread in $\alpha_j$ within a team. Suppose we order the players on each roster from best to worst by their posterior means $\hat\alpha_j$. Averaging across rosters, a team's best player typically has $\hat\alpha_j \approx 2.9$, the fourth-best player $1.8$, and the sixth-best $0.7$. Since 30 minutes of playing time lowers a player's expected contribution by about $1.05$ points per 100 possessions, a typical team's best player after 30 minutes performs about as well as its fourth-best player does when fresh. Likewise, the fourth-best player after 30 minutes performs about as well as a fresh sixth-best player.

Figure~\ref{fig:theta_winpct} shows the posterior team effects $\theta_T$ for the ten teams with the highest and the ten teams with the lowest winning percentages in games between Power Four teams, over the seasons each team appears in our data. Because $\theta_T$ enters the prior mean of every player on team $T$, it captures a shift in the baseline ability of that team's players beyond what their minutes per game imply. The estimated team effects line up closely with team success. The six teams with the best Power Four records (Houston, Duke, Purdue, Auburn, Tennessee, and Alabama) are also the top six of the 68 teams in $\hat\theta_T$, and several of the teams with the worst records, including Minnesota, Georgia Tech, Arizona St., and Washington, rank near the bottom. Among the teams shown, the largest disagreements are Colorado and Utah, which joined the Big 12 in 2024--25 and have only one season in our data. With 25 and 23 games, respectively, compared with an average of about 98 for teams present in all four seasons, their team effects are informed by less data and are therefore pulled more strongly toward the prior mean of zero.

\subsection{Differences between MAPM and RAPM}
\label{sec:mainresult}

\begin{figure}[H]
    \centering
    \begin{subfigure}[b]{0.325\linewidth}
        \centering
        \includegraphics[width=\linewidth]{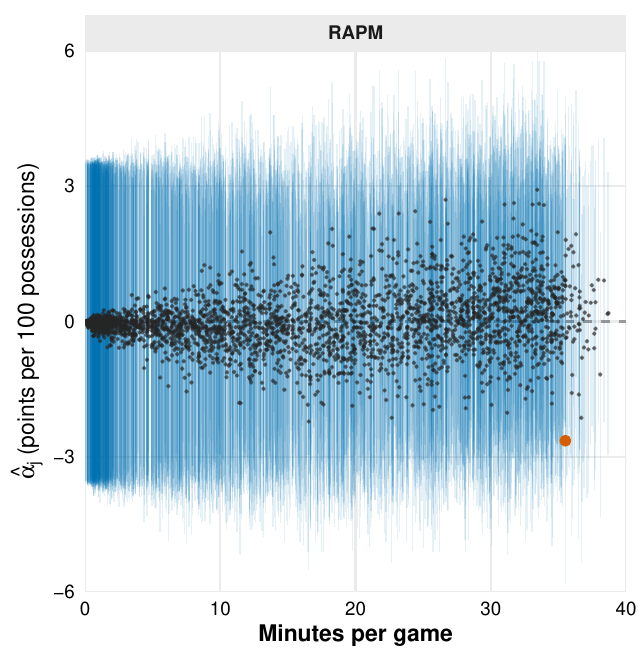}
        \caption{}
        \label{fig:compare_rapm}
    \end{subfigure}
    \hfill
    \begin{subfigure}[b]{0.325\linewidth}
        \centering
        \includegraphics[width=\linewidth]{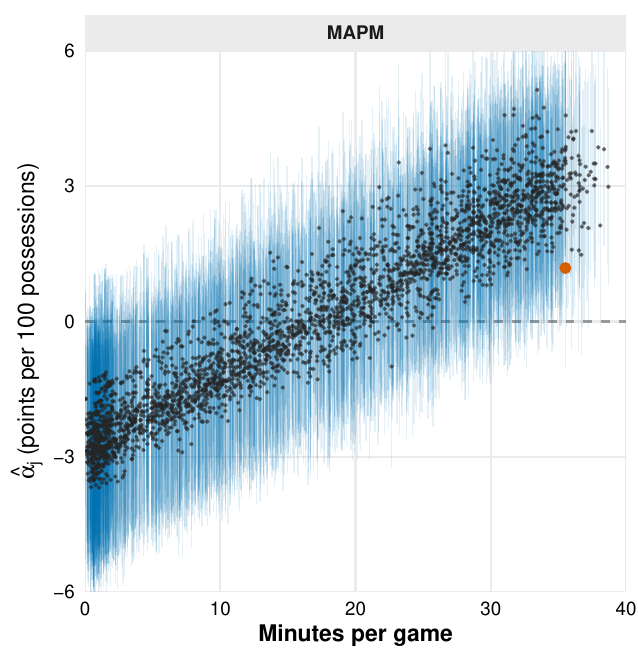}
        \caption{}
        \label{fig:compare_mapm}
    \end{subfigure}
    \hfill
    \begin{subfigure}[b]{0.325\linewidth}
        \centering
        \includegraphics[width=\linewidth]{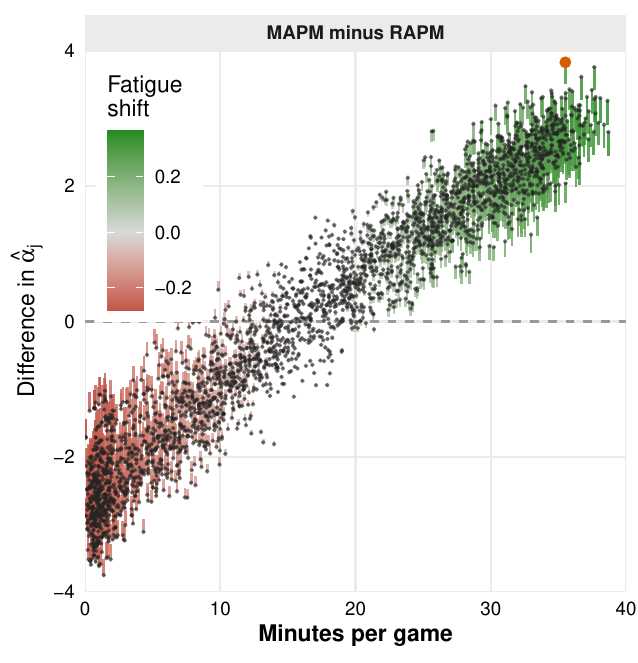}
        \caption{}
        \label{fig:compare_diff}
    \end{subfigure}
    \caption{Comparison of RAPM and MAPM estimates. Posterior means (black points) and 95\% credible intervals (blue segments) of $\alpha_j$ against season average minutes per game under (a) RAPM and (b) MAPM. In (c), points show the difference between each player's MAPM and RAPM posterior means. Each segment extends to the corresponding difference for a model with the minutes-informed prior but no fatigue effect, so its length and color show the portion of the difference attributable to fatigue. The orange point is El Ellis (Louisville, 2022--23), the player with the lowest RAPM estimate. 
    }
    \label{fig:rapm_vs_fapm}
\end{figure}

To appreciate what MAPM adds, it is helpful to compare it to standard RAPM. Figure~\ref{fig:rapm_vs_fapm} compares our MAPM estimates to those from a typical Bayesian RAPM, which we obtain by setting $\phi = 0$, $\omega = 0$, and $\theta_{T_j} = 0$ for all $j$ (i.e., no fatigue effect and a zero-mean normal prior on $\alpha_j$). Figures~\ref{fig:compare_rapm} and~\ref{fig:compare_mapm} show the estimates from each model against minutes per game, and Figure~\ref{fig:compare_diff} shows their differences.

Relative to MAPM, RAPM generally rates low-minute players higher and high-minute players lower. For players averaging 10 or fewer minutes per game, the MAPM estimate is on average 2.0 points per 100 possessions lower than the RAPM estimate. For players averaging more than 30 minutes, it is on average 2.5 points higher.

Most of this difference comes from the minutes-dependent prior in \eqref{eq:minutes_prior}. RAPM shrinks every player toward zero, so a reserve with a handful of minutes is estimated to be an average Power Four player, as seen in the concentration of points near $\hat\alpha_j = 0$ at the left of Figure~\ref{fig:compare_rapm}. MAPM instead shrinks players toward a mean that depends on their team and minutes, and the data support this relationship: the 95\% credible interval for $\omega$ is well above zero. As a result, players with near-zero minutes have estimates centered around $-2.5$ (Figure~\ref{fig:compare_mapm}). This is consistent with \cite{watts2026dummy}, who find that representing dropped low-minute players with dummy variables improves RAPM's out-of-sample performance, and that the coefficients on those variables are negative.

The fatigue effect pushes in the same direction, but by less. Because RAPM's constant coefficient blends a player's fresh and fatigued minutes, heavy-minute players absorb the cost of the fatigue they accumulate. The colored segments in Figure~\ref{fig:compare_diff} illustrate this contribution. Accounting for fatigue lowers the estimates of players averaging fewer than about 12 minutes per game and raises the estimates of those averaging more, by about 0.27 points per 100 possessions on average for players above 25 minutes.

El Ellis's 2022--23 season at Louisville (orange point in each panel of Figure \ref{fig:rapm_vs_fapm}) provides a stark example of these differences. Ellis averaged 36 minutes per game and a team-leading 17.7 points per game for a team that finished 4--28.  Ellis also has the lowest baseline RAPM estimate of any player in our data ($-2.6$).  It is not plausible that the leading scorer on even a struggling Power Four team was the worst player in these conferences over four seasons.  By contrast, while MAPM still gives Ellis the lowest estimate among players averaging 36 minutes per game at $\hat\alpha_j = 1.2$, this estimate puts him at the 66th percentile of all players.

%% file: section_optimization.tex
A standard APM model has little to say about how a coach should distribute minutes within a game. If each player's value were constant, the best strategy would simply be to play the best five players for all 40 minutes. Once a player's value depends on their cumulative minutes played, however, minute-allocation decisions become a genuine trade-off between using stronger players and keeping them fresh.  Our model can be used to analyze this major coaching decision directly.

\subsection{Optimization problem}
\label{sec:opt_problem}

We formulate the playing-time allocation problem as choosing the number of minutes each player on a given roster $r$ should play in order to maximize the team's total MAPM over the course of a game. Let $m_j$ denote the total minutes allocated to player $j$, where $j = 1,\ldots,J_r$ indexes the players on roster $r$. Player $j$'s instantaneous contribution after $t$ cumulative minutes is $\beta_j(t) = \alpha_j + \phi t$ (see Equation~\ref{eq:beta}), hence a player who plays $m_j$ minutes contributes, in aggregate,
\begin{equation}
\int_0^{m_j} (\alpha_j + \phi t)\, dt \;=\; \alpha_j m_j + \frac{\phi}{2} m_j^2.
\label{eq:player_contribution}
\end{equation}
Under our model, this contribution is independent of 1) when those minutes occur, 2) which teammates share the court during them, and 3) the opposing lineup's players.  This independence allows us to optimize over each player's total minutes directly. Without it, determining total minutes would require choosing which five players to put on the court at every moment of the game and then tallying each player's minutes, which is a far less tractable problem.\footnote{For the interested reader, Appendix \ref{app:optimization} lays out the mathematical connection between the optimization of shifts and the optimization of playing time.}

Summing the contributions given by \eqref{eq:player_contribution} over the roster yields the objective function we maximize:
\begin{align}
\max_{m_1,\dots,m_{J_r}} \quad & \sum_{j=1}^{J_r} \left[ \alpha_j m_j + \frac{\phi}{2} m_j^2 \right] \label{eq:objective} \\
\text{s.t.} \quad & 0 \le m_j \le 40, \quad j = 1,\dots,J_r, \label{eq:constraint_1} \\
& \sum_{j=1}^{J_r} m_j = 5 \cdot 40, \label{eq:constraint_2}
\end{align}
where the constraints in \eqref{eq:constraint_1} and \eqref{eq:constraint_2} reflect the fact that each player can only play between 0 and 40 minutes, and that five players must be on the court for all 40 minutes of the game.
Intuitively, the linear term $\alpha_j m_j$ in \eqref{eq:objective} rewards allocating more minutes to stronger players, while the quadratic term captures fatigue-induced diminishing returns (assuming $\phi < 0$). 

In addition to \eqref{eq:constraint_1} and \eqref{eq:constraint_2}, we impose positional constraints to avoid unrealistic scenarios such as five centers or five point guards playing at the same time. The NCAA records basketball positions as guard, forward, and center. Teams typically play either three guards and two bigs (forwards or centers) or two guards and three bigs.  Letting $G_j$ and $B_j$ indicate whether player $j$ is a guard or a big, respectively, we ensure that each allocation can be played with at least two guards and two bigs on the court at all times by adding the constraints
\begin{align}
\sum_{j=1}^{J_r} m_j G_j &\ge 2 \cdot 40 \label{eq:guards_constraint} \\
\sum_{j=1}^{J_r} m_j B_j &\ge 2 \cdot 40. \label{eq:bigs_constraint}
\end{align}
Although these constraints restrict only total minutes, any allocation that satisfies them can be arranged so that at least two guards and two bigs are on the court at every moment of the game, which follows from a classical result in scheduling theory \citep{mcnaughton1959scheduling}.
Letting $\boldsymbol{\alpha}_r = (\alpha_1,\ldots,\alpha_{J_r})$ collect the effects of the $J_r$ players on roster $r$, we denote the solution to this problem by $\mathbf{m}^*(\boldsymbol{\alpha}_r,\phi) = (m_1^*,\ldots,m_{J_r}^*)$.

We acknowledge that a coach's objective is typically more complicated than this. Coaches must weigh considerations such as player development, injury risk, and rest for future games when allocating playing time, none of which our formulation captures.  However, there are certainly instances in which a coach is purely trying to maximize the team's probability of winning the game. In these situations, maximizing the expected point differential is generally a close surrogate, since over the course of a full game, win probability is driven primarily by expected point margin \citep{stern1994brownian, skinner2011scoring}.  Even when a coach has other objectives, the resulting allocation provides a useful benchmark against which to compare their decisions.

\subsection{Computation and results}


Because $\boldsymbol{\alpha}_r$ and $\phi$ are unknown, the optimal allocation $\mathbf{m}^*(\boldsymbol{\alpha}_r,\phi)$ is itself uncertain and must be estimated. We thin our posterior sample to $S = 1000$ draws and, for each roster, solve the optimization problem once for each draw $(\boldsymbol{\alpha}_r^{(s)},\phi^{(s)})$ using the \texttt{cvxr} package \citep{fu2020cvxr}. The resulting solutions $\mathbf{m}^*(\boldsymbol{\alpha}_r^{(s)},\phi^{(s)})$, $s = 1,\ldots,S$, are draws from the posterior distribution of the optimal allocation for roster $r$, which we use to quantify uncertainty in each player's recommended minutes. For the 3.4\% of thinned draws with $\phi^{(s)} > 0$, we set $\phi^{(s)} = 0$, which corresponds to no fatigue effect. 

\begin{figure}[ht]
    \centering
    \begin{subfigure}[b]{0.445\linewidth}
        \centering
        \includegraphics[width=\linewidth]{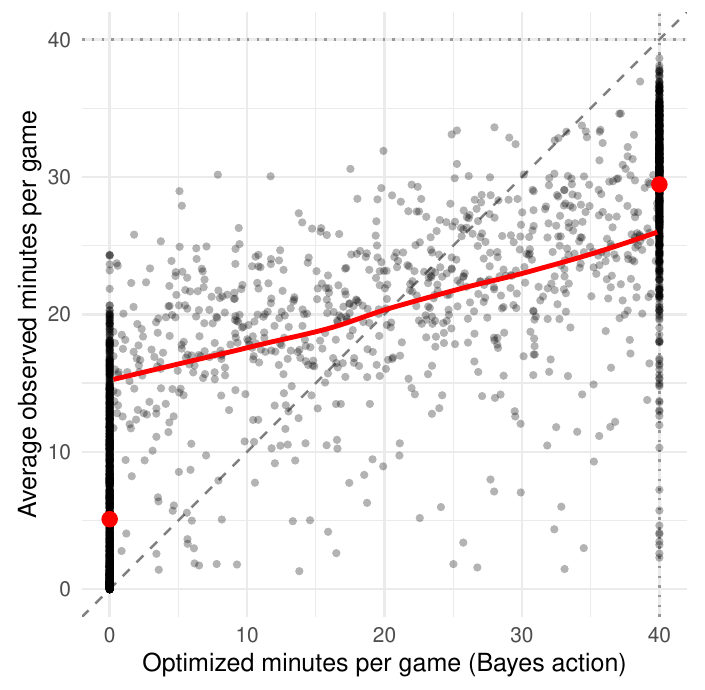}
        \caption{}
        \label{fig:opt_vs_actual_mhat}
    \end{subfigure}
    \hfill
    \begin{subfigure}[b]{0.545\linewidth}
        \centering
        \includegraphics[width=\linewidth]{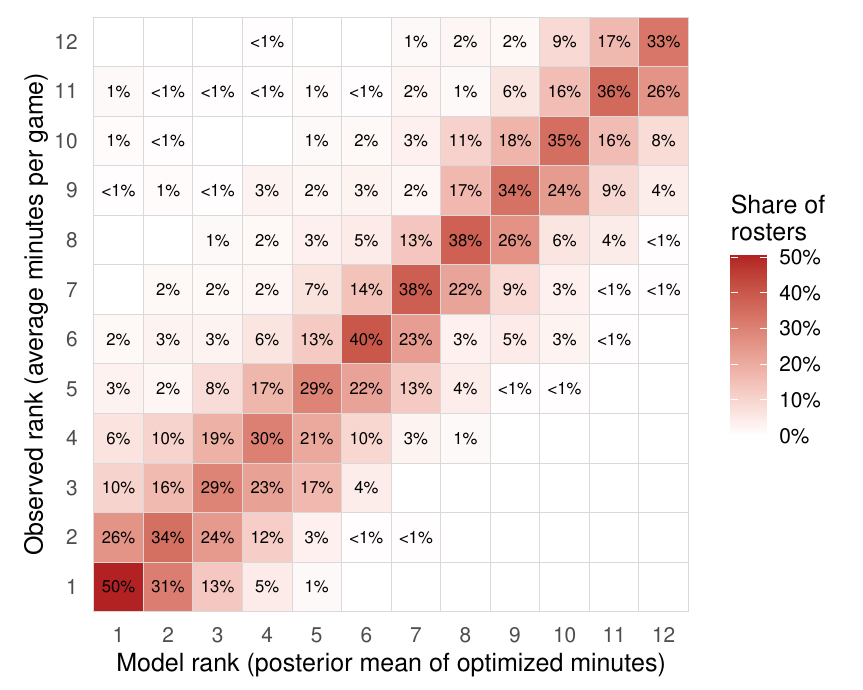}
        \caption{}
        \label{fig:opt_vs_actual_rank}
    \end{subfigure}
    \caption{(a) Optimized versus actual minutes for all 231 rosters. Each point is a player, plotted at the Bayes action $\widehat{m}_j$ ($x$-axis) and the player's average regular-season minutes per game ($y$-axis). The red curve is a loess smoother fit to players with $0 < \widehat{m}_j < 40$, and the two red points give the average observed minutes of players assigned exactly $\widehat{m}_j = 0$ (51\% of players) or $\widehat{m}_j = 40$ (24\% of players). 
    Of the players with $\widehat{m}_j = 0$, 39\% averaged less than one observed minute per game, so many points overlap near the origin. (b) Players ranked within each roster by the posterior mean of their optimal minutes (horizontal axis) and by observed minutes per game (vertical axis). Each cell gives the share of rosters with at least $k$ players in which the model's $k$th-ranked player held that observed rank. Only ranks 1 through 12 are shown, so columns may sum to less than 100\%.}
    \label{fig:opt_vs_actual}
\end{figure}

To show a single recommended minute allocation for roster $r$, we use the Bayes action \citep{berger1985statistical} with respect to the team's point differential, that is, the allocation that maximizes the team's posterior expected point differential,
\begin{equation}
\widehat{\mathbf{m}}_r = \argmax_{\mathbf{m}} \; E\!\left[\sum_{j=1}^{J_r} \left(\alpha_j m_j + \frac{\phi}{2} m_j^2\right) \,\middle|\, \mathbf{y}\right] = \argmax_{\mathbf{m}} \; \sum_{j=1}^{J_r} \left[\hat{\alpha}_j m_j + \frac{\hat{\phi}}{2} m_j^2\right],
\label{eq:bayes_alloc}
\end{equation}
subject to the same constraints \eqref{eq:constraint_1}--\eqref{eq:bigs_constraint}, where $\hat{\alpha}_j$ and $\hat{\phi}$ are posterior means.\footnote{Because the objective is linear in the parameters, the Bayes action is obtained by solving the problem once at the posterior means.} We write $\widehat{\mathbf{m}}_r = (\widehat{m}_1,\ldots,\widehat{m}_{J_r})$, so that $\widehat{m}_j$ is the recommended number of minutes for player $j$.
Figure~\ref{fig:opt_vs_actual_mhat} plots each player's Bayes action $\widehat{m}_j$ against the player's average minutes per game in the regular-season games in our data.

The Bayes action assigns zero minutes to 51\% of players and the full 40 minutes to 24\% of players. In the observed data, the players assigned zero minutes by the Bayes action ($\widehat{m}_j = 0$) actually averaged 5.1 minutes per game, while those with $\widehat{m}_j = 40$ actually averaged 29.5. Relative to the model, coaches give more minutes to reserves and fewer minutes to top players, with the smoother crossing the 45-degree line near 20 minutes. In terms of rotation depth, the Bayes action gives minutes to a median of seven players across the 231 rosters, whereas in actual regular-season games, a median of nine players per team appeared.

These discrepancies are not surprising.  Figure~\ref{fig:opt_vs_actual_mhat} shows how minutes would be allocated if the only objective were to maximize score differential and if in-game fatigue were the only reason to rest players.  Of course, coaches' actual objectives are much more complicated.  They must consider foul trouble, matchup considerations, and longer-term objectives including injury risk and player development, all of which push coaches toward deeper rotations.   

We expect closer agreement in the rank order of players in terms of optimal versus observed minutes. Figure~\ref{fig:opt_vs_actual_rank} shows, for each model rank, the share of rosters in which that player held each rank in actual minutes per game.  Because $\widehat{\mathbf{m}}_r$ assigns exactly 0 or 40 minutes to many players, ranking players by the Bayes action produces many ties. Hence, to compare orderings, we instead rank players within each roster by the posterior mean of their optimal minutes, $E(m_j^* \mid \mathbf{y})$. 

In this view, the model and coaches largely agree. 
Most of the mass lies on or near the diagonal, particularly at the top of the rotation. The model's top-ranked player was also the coach's most-used player on 50\% of rosters and was among the coach's two most-used players for 76\%. The median within-roster Spearman correlation between the two orderings is 0.94. Note that part of this agreement is built into the model, since the prior for $\alpha_j$ in Section~\ref{sec:meth} is centered on the player's average minutes per game, which pulls the model's ordering toward the coach's, especially for players with few minutes. 

\subsection{Must-win games}

\begin{figure}[p]
    \centering
    \includegraphics[width=.8\linewidth]{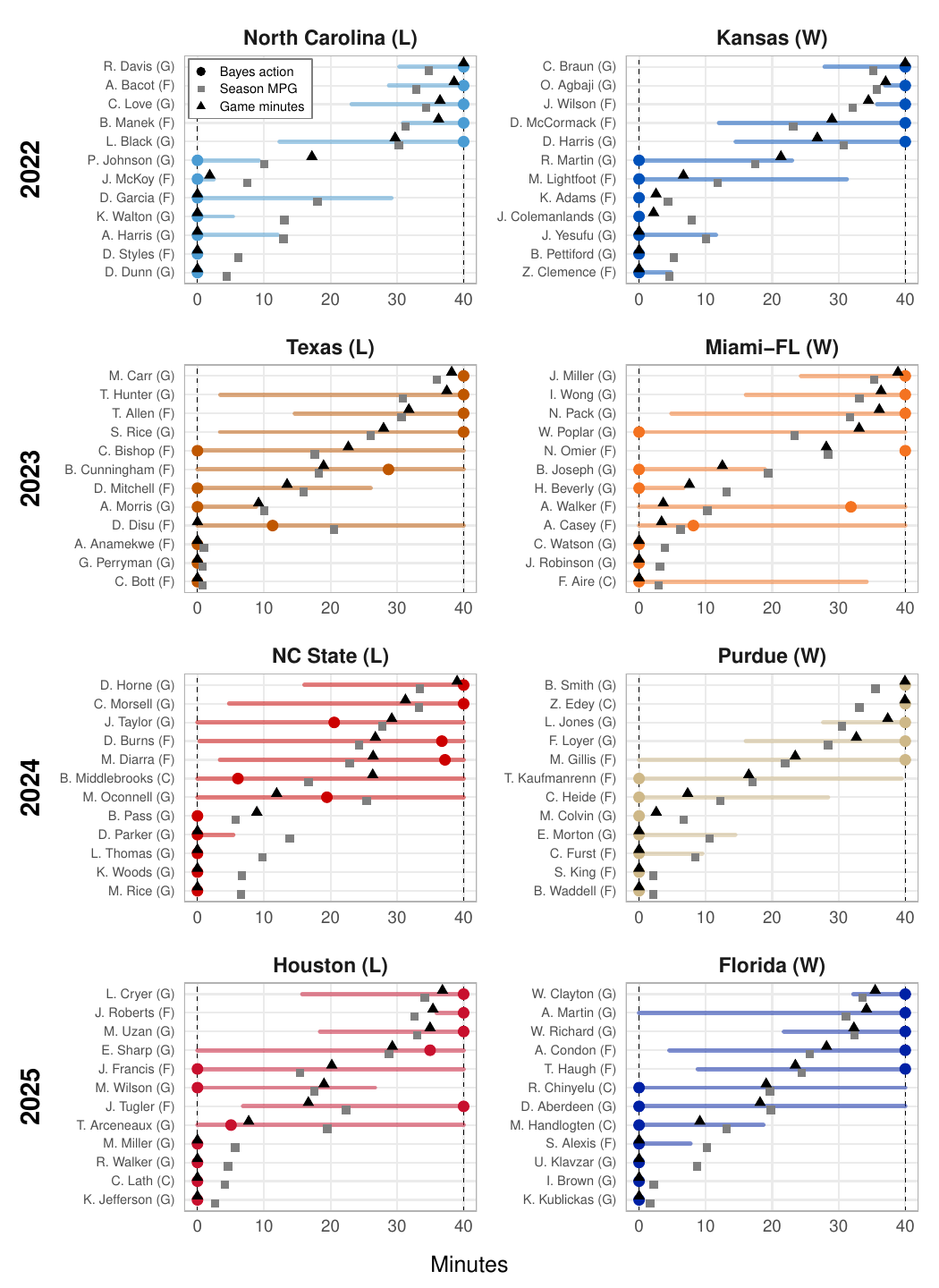}
    \caption{Optimized minutes for both teams in each season's final postseason game between two Power Four teams. Rows are seasons, with the losing team (L) on the left and the winning team (W) on the right. Within each panel, players are sorted by decreasing minutes played in the selected game, with ties broken by season average minutes per game, and only the 12 players with the most minutes per game that season are shown. Colored circles show the Bayes action $\widehat{m}_j$, computed for the full roster, and line segments span the 5th to 95th percentiles of the posterior distribution of optimized minutes $m_j^*$. Gray squares show each player's average minutes per game that season, and black triangles show the minutes played in the selected game.}
    \label{fig:champ}
\end{figure}

The optimization problem given by \eqref{eq:objective}--\eqref{eq:bigs_constraint} assumes that a coach seeks to maximize the team’s chance of winning a single game without accounting for longer-term objectives (e.g., player development, injury risk, or rest for future games). This assumption is most plausible in high-stakes postseason games, particularly the national championship, where there are no future games that season. If longer-term objectives explain part of the gap between observed and optimized minutes, then we would expect that gap to narrow in these games. To explore this, we examine the last game of each postseason played between two Power Four teams, since our data include only games between teams from these conferences. Figure~\ref{fig:champ} shows the observed and optimized minutes for both teams in each game. In 2022 and 2025, these were the national championship games. In 2023, the selected game was the Elite Eight (quarterfinal) matchup between Texas and Miami-FL; in 2024, it was the Final Four (semifinal) matchup between NC State and Purdue.

Coaches' decisions in these games were generally closer to the model's recommendations than their season averages were. Of the 96 players shown, 79\% had actual minutes (triangles) between their season average (squares) and the Bayes action (circles), inclusive. Actual minutes fell within the 90\% credible interval for $m_j^*$ (colored bars) for 86\% of players, compared with 58\% for season averages. 
This pattern is expected since longer-term objectives, such as player development and managing workload, lead coaches to spread minutes more evenly during the season. 

Beyond the precise minute recommendations, the $m_j^*$ distributions appear to identify the main rotation for several teams. For 2023 Texas, eight of the nine players whom the model identified as possible rotation players appeared in the selected game. For 2024 NC State, the recommended-minute distributions drop after the seventh player; those seven players and one additional player appeared. For 2025 Houston, the eight players with nonzero recommended minutes in the posterior were the eight who played in the championship game. 

Overall, our optimization finds that most teams would benefit by playing their best players more and some players not at all. In addition to the above evidence from winner-take-all games in the NCAA tournament, we also see recent anecdotal evidence of this in coaches' choice of minutes in 2026. 2026 NBA draft number one pick AJ Dybantsa made headlines in February 2026 by having his ``most complete game'' when playing all 40 minutes of a game against Iowa State \citep{lundquist2026dybantsa}.  Later, in the 2026 NCAA tournament, underdog Siena played five players for essentially the whole game against powerhouse Duke and kept the score close despite eventually losing.

We emphasize that exact agreement between the model recommendations and the actual minutes is not expected. Injuries, foul trouble, and game-specific matchups influence coaching decisions in ways the optimization does not account for.  Additionally, the recommended allocations depend on the position constraints in \eqref{eq:guards_constraint}--\eqref{eq:bigs_constraint}, which require at least 80 minutes from guards and at least 80 minutes from forwards and centers. For example, NC State’s four highest-rated players in 2024 (Horne, Morsell, Taylor, and O'Connell) were listed as guards, so they could not all play 40 minutes under these constraints.

%% file: section_discussion.tex
In this paper, we present minutes-adjusted plus-minus, or MAPM, a new methodology for jointly estimating holistic measures of player ability and a global player fatigue rate.  We chose to base this work on adjusted plus-minus (APM) as it measures a player's whole contribution while in the game and is not biased by the choice of what box score statistics are kept in a particular sport or league. Our methodology has two key contributions. First, by employing a varying coefficient in place of the usual APM estimate, we allow a player's impact to decrease linearly with the player's aggregate time played. 
Second, carefully chosen priors allow coaches' priors (how minutes are allotted to players) to guide but not constrain the model in estimating player-level effects. 

We apply this methodology to NCAA basketball players from the Power Four conferences in the four seasons after the global pandemic (2021--2025). The model's posterior estimates highlight MAPM's two key innovations. First, we estimate that, on average, a player's impact diminishes by 0.035 points per 100 possessions for each minute they play. 
Second, players' MAPM coefficients, i.e. their impact when first in the game, are zero on average for players who play 16.5 minutes per game, while players averaging near zero minutes per game have MAPM coefficient estimates of around $-2.5$. We submit that this reflects true player skill levels better than RAPM, which holds the mean of all player coefficients at zero and only allows the variance across players to change as they have more observations in the dataset.  

The posterior distributions of player effects and the global fatigue parameter yield an opportunity to find the distribution of minutes for each player. We assume teams are seeking to maximize their team strength in terms of aggregate MAPM over a whole game, such that other considerations like player development and injury risk are not of concern. Our optimization finds that most teams would benefit by playing their best players more and some players not at all, and we see that coaches' choice of minutes in winner-take-all games in the NCAA tournament often lie closer to this recommendation than the players' season average minutes.

The proposed model and results depend on several assumptions that are reasonable to question. Our model measures fatigue as a linear decrease in APM due to time played. Likely, a fatigue function is a concave decreasing function of exertion, not time played. Furthermore, this assumes fatigue is homogeneous, when players' conditioning levels certainly vary. Lastly, this operational definition of fatigue does not allow players to recover some ability when resting on the bench; treating rest periods as zero change as we currently do means that a true fatigue rate likely has greater magnitude than what we have estimated.  

These are all potential areas of future research, and likely can be addressed by using more detailed data. Ideally we could use biomechanical and/or tracking data to align fatigue with a player's velocity, acceleration, heart rate, and so forth.  However, these data sources are not publicly available for major leagues and wealthy sports, and are often not available at all for other sports or leagues.  We believe a novel part of this paper's method is its generalizability to many other sports that use RAPM, such as hockey, soccer, American football, volleyball, and more \citep{macdonald2025using}.  As our proposed methodology only requires shift-level data, which is often constructed with play-by-play data, our approach can be implemented and fatigue rates studied even without access to expensive data sources.

%% file: appendix_table.tex
\begin{table}[H]
\centering
\small
\begin{tabular}{clrrr}
Parameter & Interpretation & Posterior Mean & 2.5th Percentile & 97.5th Percentile \\
\hline



$\sigma_\alpha$ 
  & Standard deviation of player fixed effects
  & 1.154
  & 0.936
  & 1.371 \\

$\sigma_\theta$ 
  & Standard deviation of team fixed effects 
  & 0.602
  & 0.467
  & 0.763 \\

$\sigma_y$ 
  & Standard deviation of response variable
  & 126.886
  & 126.295
  & 127.483 \\
  
\hline
\end{tabular}
\caption{Posterior summaries of the model's standard deviation parameters.
}
\label{tab:posterior_sd}
\end{table}

%% file: appendix_optimization.tex
Here we show that choosing which players are on the court at each moment of a game leads to the playing-time problem in Section~\ref{sec:opt_problem}. Our data are recorded in shifts, but coaches do not know in advance when shifts will start and end. We therefore divide a 40-minute game into $I$ intervals of equal length $\tau$, so that $\tau I = 40$. In this appendix, $i = 1,\ldots,I$ indexes these intervals rather than the observed shifts. Because we consider only one team, we let $x_{ij} = 1$ if player $j$ is on the court during interval $i$ and $x_{ij} = 0$ otherwise. We show that as $\tau \rightarrow 0$, choosing a lineup for each interval becomes a problem of choosing each player's total playing time.

Assuming we want to maximize MAPM at all points throughout the game, we'd want to maximize 
\begin{align*}
    \max_{x_{ij} \in \{0,1\} } \quad & \sum_{i=1}^I \sum_{j=1}^{{J_r}} \beta_j(t_{ij}) x_{ij}  
\end{align*}
over the $I$ intervals and ${J_r}$ players on roster $r$, subject to constraints of basketball rules, i.e. $\sum_{j=1}^{{J_r}} x_{ij} = 5, \forall i$. For now we ignore the constraints and focus on the maximand.
 Each interval's value depends on the time played in previous intervals as $t_{ij}$ is the time played before the current interval, which would be $t_{ij} = \sum_{k<i} \tau x_{kj}$.   Now our model assumes a structure for $\beta_{j}(t_{ij}) = \alpha_j + \phi t_{ij}$, so $\beta_{j}\left(\sum_{k < i} \tau x_{kj} \right) = \alpha_j + \phi \left(\sum_{k < i} \tau x_{kj} \right)$ such that 
\begin{align*}
    \max_{x_{ij} \in \{0,1\} } & \sum_{i=1}^{I} \sum_{j=1}^{{J_r}}  \left[
    \alpha_j + \phi \left( \sum_{k < i} \tau x_{kj} \right)\right] x_{ij}.
\end{align*}

Now we swap the order of the summation to focus on the summand over $i$ and multiply by the interval length $\tau$, which does not change the maximization as $\tau>0$.  
\begin{align*}
    \max_{x_{ij} \in \{0,1\} } & \sum_{j=1}^{{J_r}}  \sum_{i=1}^{I}  \left[
    \alpha_j + \phi \left( \sum_{k < i} \tau x_{kj} \right)\right] x_{ij} 
    \tau
\end{align*}
Note that when $x_{ij} = 0$, the equation does not change. Also, $x_{ij} = 0$ does not affect other values of the summand (only when $x_{ij} = 1$ are other values changed). Thus, instead of summing over $i = 1,...,I$, we could look at the series from the first interval played to the final interval played, $\ell = 1,..., L_j$: 
\begin{align*}
    \sum_{i=1}^{I}    \left[ \alpha_j + \phi \left( \sum_{k < i} \tau x_{kj} \right)\right] x_{ij}  
    \tau 
 &= \tau
    \left[ \left(\alpha_j + \phi ( 0 )\right)  + \left(\alpha_j + \phi ( \tau )\right) + \left(\alpha_j + \phi ( 2\tau )\right) ... + \left(\alpha_j + \phi \tau \left( L_j - 1 \right)\right)\right]
   \\   &= 
         \sum_{\ell=1}^{L_j}   \left(\alpha_j + \phi \tau  (\ell-1)   \right)\tau
\end{align*}
where $L_j=\sum_i x_{ij}$ is the number of intervals played by player
$j$. If we define $m_j=\tau L_j$ as player $j$'s total playing time,
this is a left Riemann sum over $[0,m_j]$. Thus, as
$\tau\to 0$,
\begin{align*}
    \lim_{\tau\to 0}
    \sum_{\ell=1}^{L_j}
    \left(\alpha_j+\phi\tau(\ell-1)\right) \tau
    &=
    \int_0^{m_j}(\alpha_j+\phi t)\,dt 
    =
    \alpha_jm_j+\frac{\phi}{2}m_j^2.
\end{align*}

As such, we can rephrase the original problem into optimizing playing time instead of the lineup in each interval:
\begin{align*}
    \max_{m_1,\dots,m_{J_r}} \quad & \sum_{j=1}^{{J_r}} \left[ \alpha_j m_j + \frac{\phi}{2} m_j^2 \right],
\end{align*}
which is the objective in \eqref{eq:objective}. The requirement that five players be on the court at all times implies $\sum_{j=1}^{J_r} m_j = 5 \cdot 40$, and because no player can play more than the full game, $0 \le m_j \le 40$.